\documentclass[reprint,superscriptaddress,amsmath,amssymb,aps,prb]{revtex4-2}

\usepackage{graphicx}
\usepackage{dcolumn}
\usepackage{bm}
\usepackage{color, colortbl}
\usepackage{soul} 

\usepackage{siunitx}
\usepackage{textcomp, gensymb}
\usepackage[nopatch=footnote]{microtype}

\begin{document}

\preprint{AIP/Metasurface}

\title[]{Broadband Absorption at Telecom Wavelengths in Planar InGaAs by Monolithically Integrated Nonabsorbing InP Metasurface}

\author{Sagar Chowdhury}
\affiliation{Department of Physics and Astronomy, University of Iowa, Iowa City, IA 52242, USA}

\author{Zhi Gang Yu}
\affiliation{Sivananthan Laboratories, Bolingbrook, IL 60440, USA}

\author{Logan M. Nichols}
\affiliation{Department of Physics and Astronomy, University of Iowa, Iowa City, IA 52242, USA}

\author{Ramachandra Bangari}
\affiliation{Department of Physics and Astronomy, University of Iowa, Iowa City, IA 52242, USA}

\author{Minou Emmad}
\affiliation{Department of Physics and Astronomy, University of Iowa, Iowa City, IA 52242, USA}

\author{Srini Krishnamurthy}
\affiliation{Sivananthan Laboratories, Bolingbrook, IL 60440, USA}

\author{John P. Prineas}
\email{john-prineas@uiowa.edu} 
\affiliation{Department of Physics and Astronomy, University of Iowa, Iowa City, IA 52242, USA}


\begin{abstract}
For high-speed and low-noise operation at the 1.55 \si{\micro\meter} telecommunication band, optoelectronic devices must achieve high quantum efficiency (QE) with a thin absorber layer. 
While a thinner absorber can lower volumetric noise and carrier transit time, it leads to poorer optical responsivity and detection efficiency.
Here we experimentally demonstrate a monolithic III-V metasurface architecture in which optical field control is separated from the absorbing semiconductor region: a nonabsorbing InP nanopillar array enhances absorption in an underlying planar, unpatterned InGaAs layer.
The InP nanopillars suppress reflection and couple normally incident light into leaky or quasi-guided modes of the InP/InGaAs stack, increasing the effective interaction length in the underlying planar InGaAs absorber without patterning it. 
While a planar 1 \si{\micro\meter} thick InGaAs layer is expected to absorb only $\sim 40\%$ of incident light of 1.55 \si{\micro\meter} wavelength, our fabricated metasurface-coupled structure exhibits absorption of approximately $87\%$ at 1.55 \si{\micro\meter} and an average absorption of $90 \pm 5\%$ over 1.25--1.65 \si{\micro\meter}. 
This metasurface can be further optimized to maintain near-perfect absorption while reducing the InGaAs absorber thickness to approximately 100~nm. 
This approach provides a potential route toward thin-absorber infrared photodetectors with enhanced optical absorption.  
\end{abstract}

\maketitle

\section{Introduction}
\label{sec:Intro}

The 1.55~\si{\micro\meter} wavelength is a preferred choice for long-distance classical communication due to its low attenuation in standard optical fiber~\cite{Kapron1970, Miya1979}. 
In addition, operating near 1.55~\si{\micro\meter} in free space benefits from higher eye-safe power limits, enabling long-range light detection and ranging, and remote sensing~\cite{Royo2019,Liang2024, Niclass2015}.
This same infrastructure advantage is now driving quantum photonics towards 1.55~\si{\micro\meter}, including fiber-based quantum key distribution and distributed quantum networks~\cite{Avesani2021, Lu2021, Morrison2023, Gisin2007}. 
As these platforms move from classical, high-power optical links toward photon-starved operation, system performance increasingly depends on detector sensitivity, requiring high external quantum efficiency (EQE) together with ultralow dark count rates to maximize signal-to-noise ratio~\cite{Saalbach2026, Wang2025, Eisaman2011, Buller2010}. 

For 1.55~\si{\micro\meter} single photon detection, superconducting nanowire single photon detectors (SNSPDs)~\cite{Marsili2011, Goltsman2001} and InGaAs\slash InP-based semiconductor avalanche detectors (APDs)~\cite{Itzler2011, Jiang2007} remain the two dominant platforms. 
While SNSPDs offer exceptional detection efficiency, low dark count rates, and low timing jitter, their cryogenic cooling requirements add operational complexities and can limit deployment in compact, scalable imaging platforms~\cite{Wu2017, Marsili2013}. 
In contrast, InGaAs APDs provide a more readily deployable semiconductor platform for compact systems~\cite{Zhang2015}.
They offer near-room-temperature operation with thermoelectric cooling and leverage a well-established III-V fabrication ecosystem. 
Despite these advantages, achieving high performance at 1.55~\si{\micro\meter} remains challenging due to the optical properties of InGaAs, which has a high refractive index and low extinction coefficient. The measured refractive index ($n = 3.53$) of InGaAs in this band results in a Fresnel reflection loss of approximately $30\%$ at the air\slash InGaAs interface. With the measured absorption coefficient $(\alpha \sim 8 \times 10^3 \, \mathrm{cm}^{-1})$ at 1.55~\si{\micro\meter}, a 1~\si{\micro\meter} thick InGaAs layer absorbs only $\sim 55\%$ of the light that enters the material. 
After accounting for the Fresnel reflection loss, this corresponds to an external single pass absorption of only $\sim 38-40\%$ of the incident light. 
Achieving near complete absorption requires either a thicker absorber or a cavity structure that increases the effective interaction length without increasing the physical absorber thickness. 
However, increasing the absorber thickness also increases the active volume, which will increase dark current or dark count rate by introducing more sites for thermally activated or defect-mediated carrier generation~\cite{Ulku2026,He2022}. 
In addition, the thicker absorber increases the carrier transit path length and broadens the transit-time spread, leading to higher timing jitter~\cite{Acconcia2023}. 
As a result, the detection fidelity is reduced, setting a higher noise floor and limiting sensitivity in low-photon-flux regimes. 
To overcome this absorption-volume trade-off, a design is needed that maintains high optical absorption in a reduced-volume InGaAs absorber while leaving carrier collection and, where applicable, avalanche multiplication to be engineered independently~\cite{Liu2025, Campbell2007}.

Metasurfaces and nanostructured light-trapping approaches have been explored to enhance absorption in thin photodetector layers, including plasmonic structures~\cite{Kumar2025, Chen2023}, dielectric metasurfaces~\cite{Zhang2022, Odinotski2026, Chowdhury2025}, and nanostructured avalanche photodiodes~\cite{Zang2017, Gao2017}. 
However, plasmonic designs can suffer from parasitic ohmic loss~\cite{Kumar2025}, while structures patterned directly into the absorbing semiconductor or carrier collecting region~\cite{Gao2017} can complicate electrical contacting and carrier extraction and may introduce additional surface related leakage. 
Another approach demonstrated use of monolithic InP meta-optics at telecom wavelengths to enhance light collection into InGaAs\slash InP photodetectors~\cite{Hiraoka2026, Zhu2026}.
Previous work has demonstrated resonant absorption enhancement in patterned Ge photodetectors~\cite{Song2021, Zhou2022} and has numerically proposed adjacent resonant structures for thin Ge absorbers~\cite{Lotfiani2024}. Separate dielectric resonator and absorber layers have also been demonstrated experimentally in thermal infrared metasurface absorbers~\cite{Chen2022}. 
More recently, Geum et~al.~\cite{Geum2024} demonstrated a thin InGaAs photodiode incorporating a rear TiO\(_x\)\slash Au guided mode resonance grating to increase optical confinement and effective path length in the absorber. 
In contrast, the present work experimentally realizes resonant absorption enhancement in a planar, unpatterned InGaAs absorber using a nonabsorbing InP metasurface formed directly within the epitaxial III--V heterostructure.

In our work, the metasurface is formed from low-loss InP and acts as a non-absorbing optical coupling layer, while the underlying planar InGaAs layer serves as the unpatterned absorbing region.
The metasurface nanopillars suppress reflection, concentrate the electric field in the absorber, thus increasing the absorption, and further couple the field into leaky or guided modes, effectively increasing the interaction length in the planar InGaAs absorber without increasing its physical thickness~\cite{Chowdhury2025}. 
Specifically, we design and fabricate dielectric metasurfaces by monolithically patterning an InP nanopillar array on a 1~\si{\micro\meter} thick epitaxial InGaAs absorber grown on InP. 
We show that the absorption, which is nominally $\sim 40\%$ in a planar absorber, is increased to over $90\%$ with the metasurface across a broad spectral range from 1.25--1.65~\si{\micro\meter}, thus overcoming the trade-off between high absorption and reduced absorber thickness. 
Equally important, this architecture with a non-absorbing metasurface restricts high absorption to the thin planar layer, providing a path toward thin absorber InGaAs photodetectors in which optical absorption can be engineered independently of carrier collection. 

\maketitle
\section{Design of Metasurface and Optimization}
\label{sec:Design}

Our device architecture employs an all-dielectric metasurface formed by etching an array of nanopillars into a thick InP layer. 
The InP is transparent and has a high refractive index at the operating wavelength, enabling strong optical field manipulation adjacent to the InGaAs absorber layer. 
Geometric parameter tuning of the nanopillars supports Mie resonance~\cite{Bonod2021, Kruk2017, Kivshar2017, Babicheva2024}, enabling these meta-elements to act as optical antennas~\cite{Chowdhury2024,Grayli2025}.
They suppress the Fresnel reflection losses and exhibit a larger optical capture cross-section than their physical footprint. 
Additionally, the periodic array of nanopillars provides in-plane momentum components that couple normally incident light into leaky or quasi-guided resonance modes~\cite{Fan2002, Gupta2025, Piper2014} supported by underlying InP\slash InGaAs layers. 
Combined, these two processes result in maximal light coupling into the system and lateral light propagation in the absorber layers more than the optical path distance required for near-perfect absorption when light travels vertically. 
This mechanism significantly reduces the need for a thicker absorber layer for near-perfect absorption, which is achievable even with absorber layers as thin as approximately 100~nm, as discussed below.

\begin{figure*}[!htbp]
    \centering
    \includegraphics[width=0.9\textwidth]{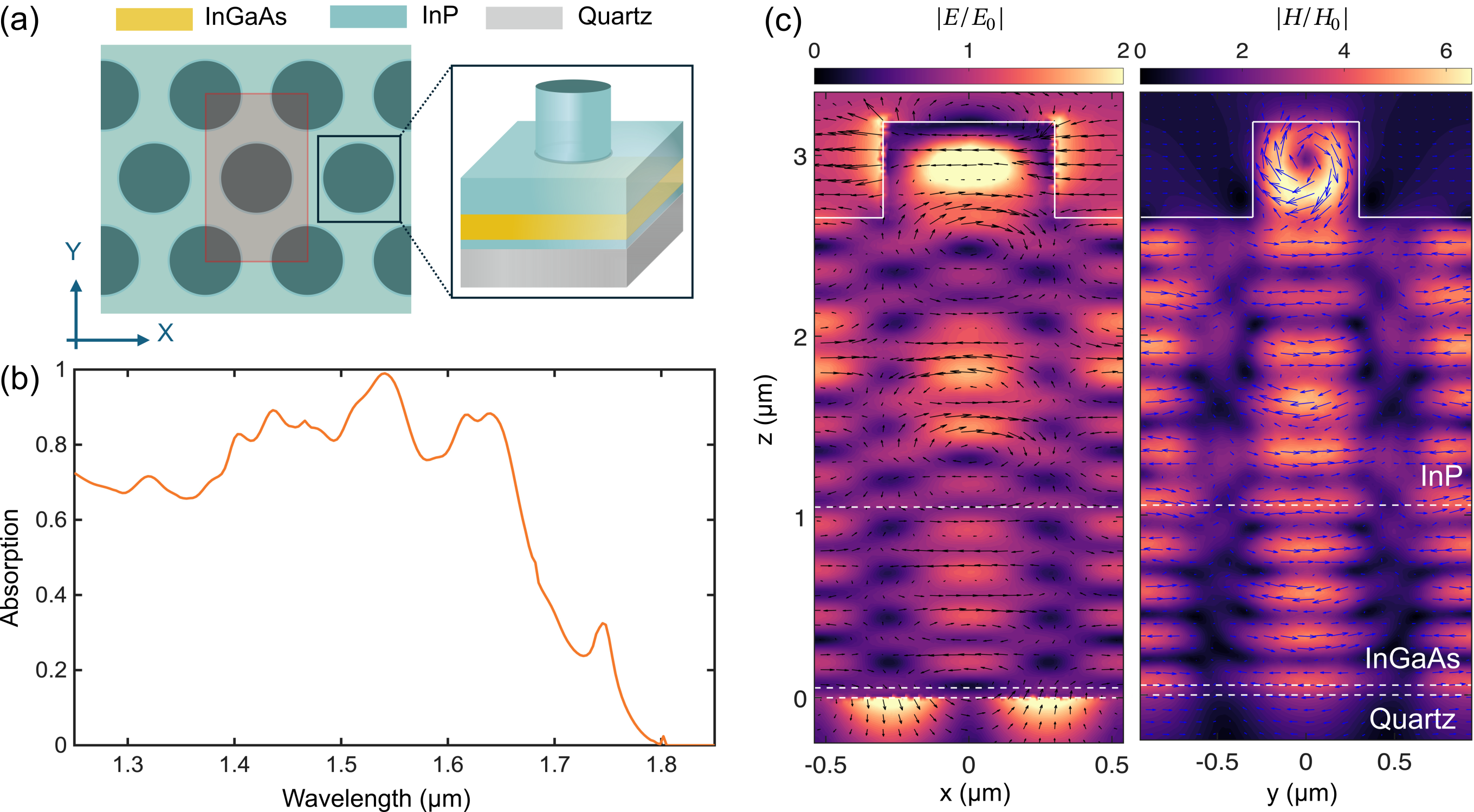}
    \caption{\textbf{Optimized dielectric metasurface design for near-perfect absorption at 1.55~\si{\micro\meter}.} (a) Top view of the InP nanopillar array, arranged in a hexagonal lattice. The red box indicates the unit cell of the hexagonal lattice. The black box indicates a single InP pillar with the underlying material stack in three dimensions. (b) Broadband absorption in the 1~\si{\micro\meter} thick InGaAs layer predicted with the optimized parameters, with near-perfect absorption around 1.55~\si{\micro\meter}. (c) Normalized two-dimensional electric and magnetic field maps in the xz-- and yz--planes, respectively, for the optimized parameters, with overlaid field vectors represented by black and blue arrows for electric and magnetic field, respectively.}
    \label{fig:initial_design}
\end{figure*}

To demonstrate the concept of achieving high absorption in a thin absorber, we developed an optimized cylindrical-pillar design for a 1~\si{\micro\meter}-thick InGaAs absorber. This absorber layer is sandwiched between a $\sim$1--2~\si{\micro\meter} thick InP layer and $\sim$50--100 nm thin InP capping layer. 
The thick InP layer serves as the metasurface layer, while the capping layer passivates and protects the InGaAs absorber layer in the following fabrication process. 
This three-layer stack is bonded onto a thick quartz substrate. 
The low index of the substrate enables optical field confinement within the semiconductor layers. 
The InP nanopillar array is fabricated in the top thick-InP layer. 
Figure~\ref{fig:initial_design}(a) displays the top view (xy-plane) and cross-sectional view of the device where InP nanopillars are arranged in a hexagonal lattice. 
The red-marked rectangular unit cell is used in COMSOL Multiphysics finite-element electromagnetic simulations. 
Periodic boundary conditions around the four sides of the unit cell are used in the simulation to model an infinite array of pillars. 
To represent an open top boundary and a semi-infinite quartz substrate, perfectly matched layers have been applied at the top and bottom of the simulation domain, preventing artificial reflections from the computational boundaries. 
An x-polarized broadband plane wave source is injected normally from the top of the pillars. 
We use a fixed refractive index ($n = 1.458$) for quartz. 
Wavelength-dependent optical constants for InP ($n = 3.17$, $k = 0$ at 1.55~\si{\micro\meter}) taken from the literature~\cite{Herzinger1995} and measured InGaAs optical constants are used in the simulation ($n = 3.53$, $k = 0.099$ at 1.55~\si{\micro\meter}). 
Extraction of the InGaAs optical constants from FTIR transmission spectra using a transfer matrix model is described in Appendix A. 
The wavelength-dependent refractive index, $n$, and extinction coefficient, $k$, are plotted in Figure A1. 
To enhance light coupling in the InGaAs layer of thickness ($t_a$ = 1~\si{\micro\meter}), we varied multiple parameters such as diameter ($d$), height ($h$) of the nanopillars, and the periodicity ($p$) of the lattice. 
We identified an optimized design for maximal light absorption in the InGaAs layer at 1.55~\si{\micro\meter} with $d$ = 0.6~\si{\micro\meter}, $h$ = 0.53 \si{\micro\meter}, and $p$ = 1.08~\si{\micro\meter}. 
Other geometric parameters such as metasurface layer thickness ($t_m$ = 1.6~\si{\micro\meter}) and capping layer thickness ($t_c$ = 55~nm) are kept fixed during the optimization steps. 
Our design predicts $\sim 98\%$ absorption at 1.55~\si{\micro\meter} with an average broadband absorption $78 \pm 7\%$ across 1.25--1.65~\si{\micro\meter} spectral band as seen in Figure~\ref{fig:initial_design}(b).

The predicted broadband absorption in this architecture primarily relies on two coupled mechanisms: wideband spectral capture by the top metasurface via low $Q$ Mie resonances, and the subsequent in-planar redirection of this light by higher-order guided modes supported in the underlying epitaxial layers. 
Efficient coupling between these two processes leads to enhanced absorption. 
Because the nanopillars are continuously integrated with the underlying high-index InP layer, their resonances couple strongly to radiative and slab mode channels, producing a relatively broad optical response. 
The nanopillars therefore behave as low $Q$ optical antennas, with radiative broadening allowing them to couple incident light over a relatively wide wavelength range rather than at a single narrow resonance. 
Figure~\ref{fig:initial_design}(c) represents the normalized electric ($|E/E_0|$, xz--plane) and magnetic ($|H/H_0|$, yz--plane) field distributions at 1.55~\si{\micro\meter} along their polarization axes. 
The 2D color maps quantify localized field enhancement driven by Mie resonance within the nanopillars before the field couples to the underlying epitaxial layers via leaky-guided modes. 
The overlaid field vectors in xz--plane show a linear electric displacement and a magnetic field vortex in yz--plane, which indicate excitation of a fundamental electric dipole (ED) mode. 
While an isolated ED exhibits a symmetric radiation profile, the asymmetric layered optical environment modifies the radiation pattern of the dipole-like resonance, preferentially directing light into modes of the underlying high-index epilayer~\cite{Spinelli2012, Novotny2006}. 
However, efficient light capture alone is insufficient to guarantee high optical absorption. 
The ultimate performance of the device is determined by the in-plane routing of the funneled light, which is governed by the dispersive phase-matching condition in the metasurface layer. 
At the operational wavelength of 1.55~\si{\micro\meter}, the periodic nanopillar array functions as a diffraction grating that supplies the requisite in-plane momentum $G_{mn}$  that allows the phase matching condition $\beta \approx k_{\parallel, inc} + G_{mn}$ to be satisfied, coupling the funneled light into higher order leaky guided modes~\cite{Liu2014, Piper2014, Wang1990}, where $\beta$ is the propagation constant of the guided mode, $k_{\parallel,inc}$ is the in-plane incident wavevector, and $G_{mn}$ is the reciprocal lattice vector.
The distinct nodes and antinodes within the epitaxial layers in Figure~\ref{fig:initial_design}(c) are consistent with coupling to leaky or quasi-guided resonant modes. 
The higher refractive index of InGaAs, together with the multilayer geometry, produces substantial modal overlap with the absorber. 
As this re-routed light propagates along the plane of the absorber, the effective optical path length increases substantially. 
This lateral propagation of light ensures efficient light absorption, allowing near-unity absorption within the 1~\si{\micro\meter} thick InGaAs layer. 
We have also plotted the $E$- and $H$-field profiles at off-peak wavelength 1.45~\si{\micro\meter}, as shown in the Supplementary Information (SI) (Figure S1), and observed electromagnetic field confinement within the nanopillar, confirming the presence of active dipolar modes and efficient light funneling to the underlying layers. 
The light-funneling mechanism and electromagnetic power coupling to the absorber layer are clearly visible in the time-averaged normalized Poynting vector map, as illustrated in SI (Figure S2). 
At 1.45~\si{\micro\meter}, however, the grating does not efficiently phase-match the incident light to the laterally propagating mode observed at 1.55~\si{\micro\meter}. 
Instead, the field forms an intense, localized standing wave antinode in the InP layer, consistent with a predominantly vertical Fabry Pérot-like resonance. 
This localized field couples to the InGaAs layer and shows $\sim 80\%$ absorption, less than the absorption realized by the lateral guided modes at 1.55~\si{\micro\meter}. 
The absorption is near $100\%$ at 1.55~\si{\micro\meter}, which is substantially larger than the external single pass absorption of  $38-40\%$ estimated for a planar InGaAs layer without a metasurface.

To further reduce the absorber thickness, we optimized the metasurface design for a 100~nm thick absorber. 
The detailed computational results are provided in SI Sec. III. 
We found that the absorption at 1550 nm is still high ($\sim 90\%$), but the absorption bandwidth is considerably reduced (to $\sim$ 12~nm) when compared to the results with the thicker absorber (Figure S4). 
We note that, in this ultrathin regime, the number of guided resonances is reduced, and the coupling between the Mie resonances of the nanopillars and the low-order guided mode supported in the underlying thin epilayers results in narrow-band absorption, as previously predicted for Si layers~\cite{Chowdhury2025}. 
The 100 nm absorber design illustrates that strong optical absorption can in principle be maintained at thicknesses relevant to short carrier transit times in InGaAs photodetectors.
For this proof-of-concept demonstration, however, we selected the design with a 1~\si{\micro\meter} thick absorber.

\section{Device Fabrication Process Flow}
\label{sec:Fabrication}

\begin{figure}[!htbp]
    \centering
    \includegraphics[width=0.48\textwidth]{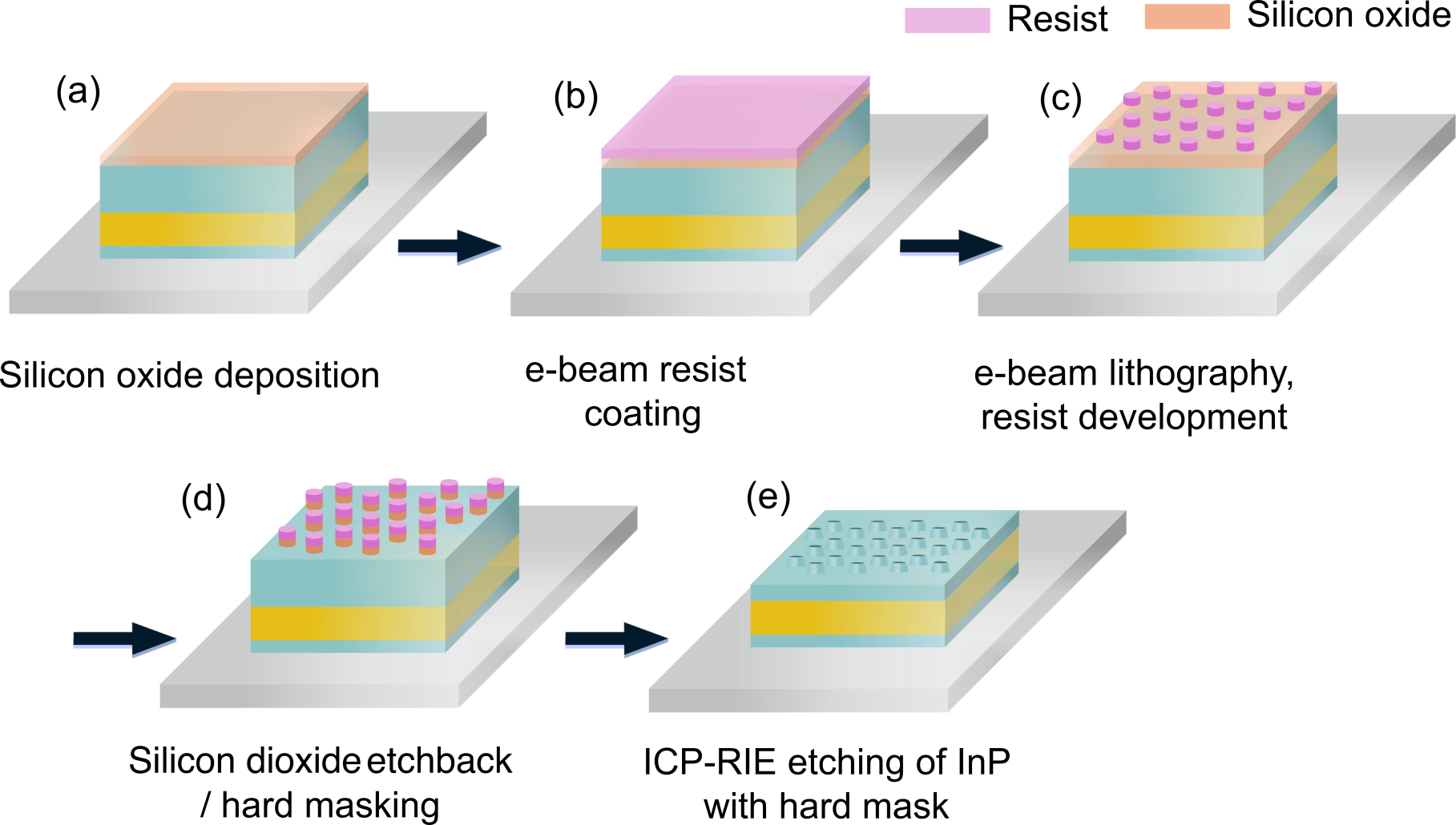}
    \caption{\textbf{Fabrication process flow.}}
    \label{fig:fabrication}
\end{figure}

The material stack was grown by molecular beam epitaxy (MBE) on an InP substrate with the following lattice-matched layers: InAlAs (1~\si{\micro\meter})\slash InP (2~\si{\micro\meter})\slash InGaAs (1~\si{\micro\meter})\slash InP (100~nm). 
We flip-chipped the sample and epoxied it epilayer down onto a low-index quartz substrate and removed both the InP substrate and InAlAs etch-stop layer through a combination of mechanical lapping and selective wet chemical etching. 
The material growth, flip chip, and substrate removal processes are explained in Appendix B.
For the subsequent lithography process, a $\sim$150~nm silicon oxide (SiO$_x$) hard mask was deposited on it by sputtering. 
A positive resist was spin-coated onto the SiO$_x$ layer, and then an array of nanopillars in a hexagonal lattice was patterned using electron-beam lithography. 
Following development, the resist pattern was transferred into the oxide layer using a CF$_4$-based reactive ion etching (RIE) process. 
The patterned oxide then acted as a hard mask for the anisotropic etching of the InP layer, performed by inductively coupled plasma (ICP)-based RIE using an N$_2$/Cl$_2$ plasma. 
The targeted etch depth for the metasurface was $\sim$600~nm. 
The nanopillar array was patterned over a total area of 5~mm $\times$ 5~mm. The step-by-step process flow is illustrated in Figure~\ref{fig:fabrication}. 
\section{Structural Measurement of the Fabricated Device}
\label{sec:SEM_study}

\begin{figure*}[!htbp]
    \centering
    \includegraphics[width=0.75\textwidth]{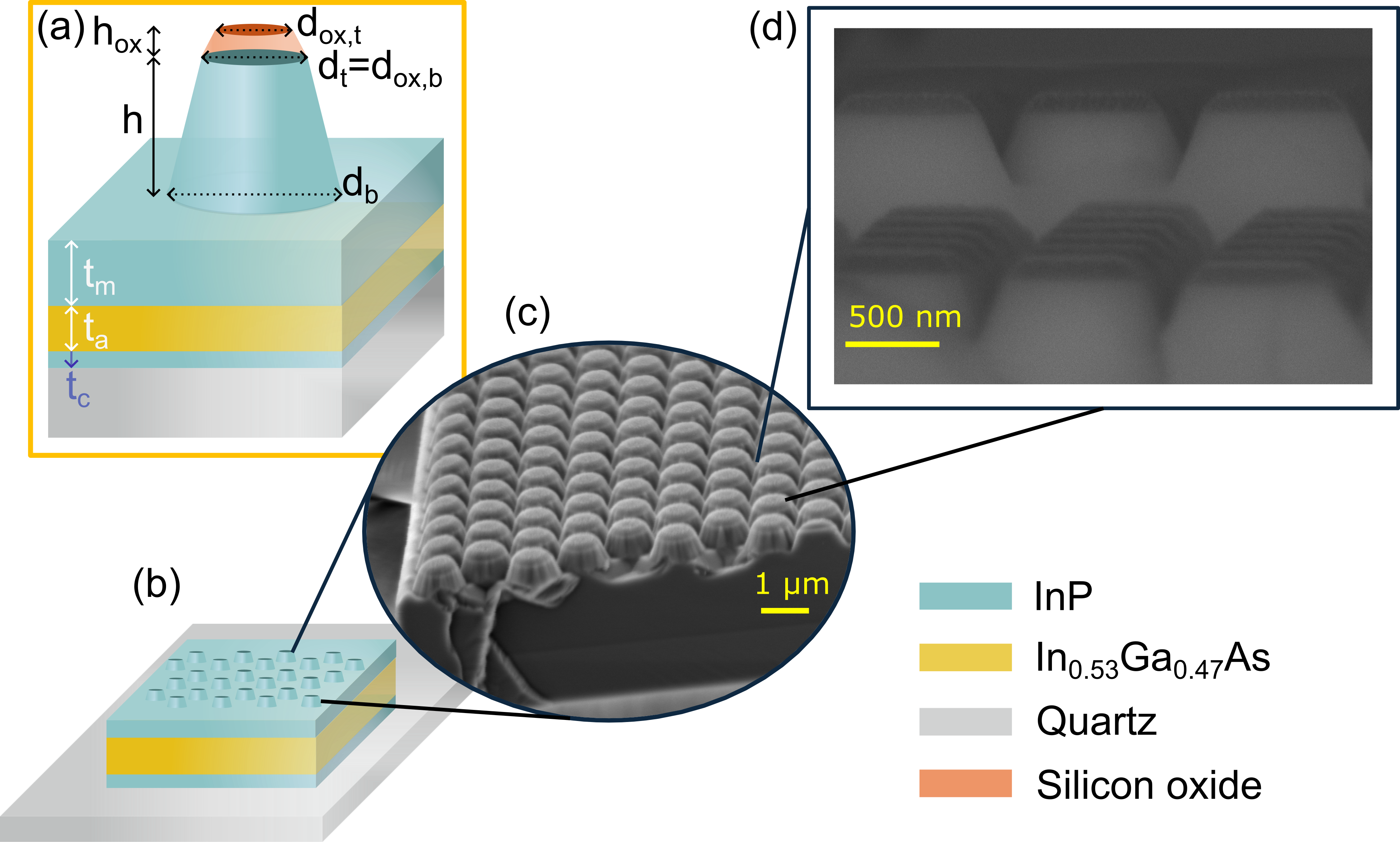}
    \caption{\textbf{SEM characterization of the fabricated InP nanopillar metasurface.} (a--b) Representative single InP pillar with notation of each parameter and nanopillar array arranged in a hexagonal lattice with the device layer stack. (c) Top view of the InP nanopillar array with the underlying material stack. (d) Cross-sectional SEM images of the nanopillars. The yellow lines indicate the length scale of the SEM images. }
    \label{fig:SEM_study}
\end{figure*}

Scanning electron microscopy (SEM) was used to evaluate the overall quality of the large-scale patterning and extract the precise dimensions of the device from both top-view and cross-sectional images. 
SEM measurements confirm that the InP pillars exhibit a truncated conical profile rather than the ideal cylindrical geometry. 
This structural deviation is a common artifact caused by the finite etch anisotropy and mask erosion during the ICP RIE process. 
A thin residual layer of silicon oxide is also observed on the pillar tops, indicating the hard mask was not entirely removed during the etching process. Figure~\ref{fig:SEM_study}(a) shows a representative single nanopillar and the underlying material stack on quartz, consisting of the remaining InP metasurface layer, 1~\si{\micro\meter} InGaAs absorber, and the thin InP capping layer. 
Figure~\ref{fig:SEM_study}(b) illustrates the graphical representation of fabricated InP conical nanopillar array distributed in a hexagonal lattice array. 
The top-view SEM image in Figure~\ref{fig:SEM_study}(c) confirms the uniform lattice consistency across the large area, and relatively flat upper surface. The underlying epitaxial stack is also visible in this image, including the unetched portion of the InP metasurface layer thickness ($t_m$) = 1.6~\si{\micro\meter}, the InGaAs absorber thickness ($t_a$) = 1~\si{\micro\meter}, and the InP capping layer thickness ($t_c$) = 100~nm. 
High magnification cross-sectional SEM in Figure~\ref{fig:SEM_study}(d), acquired from a cleaved edge of the patterned region, confirms the shape and size of the nanopillars. 
The measured structural parameters of the InP nanopillar are: top diameter ($d_t$) = 0.725~\si{\micro\meter}, bottom diameter ($d_b$) = 1.03~\si{\micro\meter}, and height of the pillar ($h$) = 0.4~\si{\micro\meter}. 
The parameters of the residual SiO$_x$ on top are: top diameter ($d_{ox, t}$) = 0.59~\si{\micro\meter}, bottom diameter ($d_{ox, b}$) = 0.725~\si{\micro\meter}, and height ($h_{ox}$)= 85~nm. 
The measured periodicity of the nanopillar array is ($p$) = 1.18~\si{\micro\meter}. 
A detailed characterization of SEM images and measurements of these geometric parameters is shown in SI Figure S6. 

\section{Measured versus Simulated Absorption of the Fabricated Device}
\label{sec:SEM_study}

\begin{figure}[!htbp]
    \centering
    \includegraphics[width=0.45\textwidth]{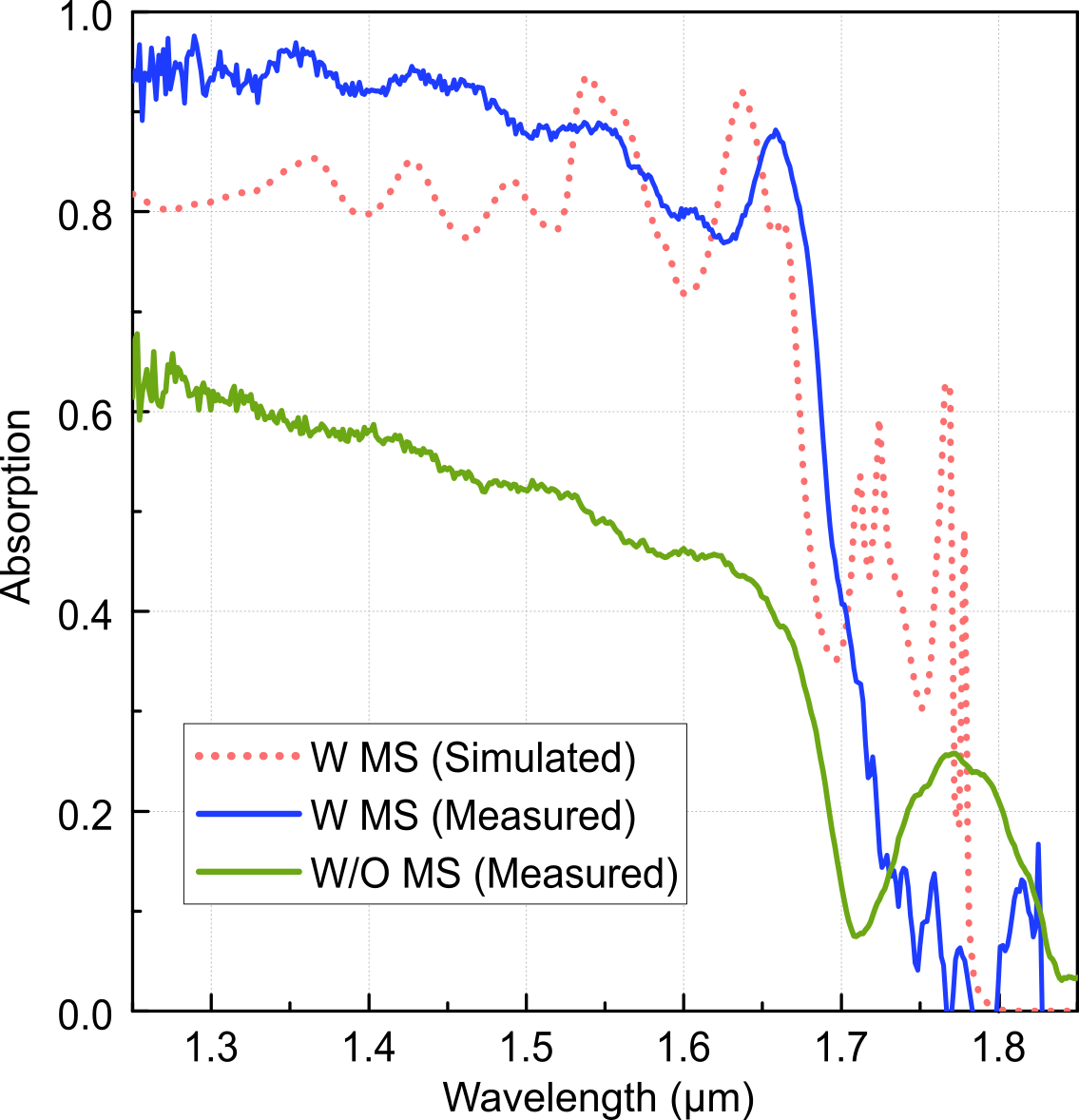}
    \caption{\textbf{Enhanced light absorption with the fabricated metasurface.} Comparison between simulated and experimentally measured absorption for the fabricated metasurface design (W MS: simulated and measured), together with the measured absorption with the planar stack without metasurface (W\slash O MS: measured).}
    \label{fig:COM_study}
\end{figure}

Fabrication produced truncated conical rather than cylindrical pillars, so the measured geometry was used in a second set of simulations. 
Figure~\ref{fig:COM_study} shows the measured absorption plot of devices with (blue) and without (green) the metasurface. 
With the metasurface, we measured an absorption of $\sim 87\%$ at 1.55~\si{\micro\meter}, and an average of $90 \pm 5\%$ across 1.25--1.65~\si{\micro\meter}, whereas those values without metasurface are $49\%$ and $\sim 54 \pm 6\%$ respectively---a nearly $2\times$ improvement.
The InGaAs absorption band edge is observed near 1.7~\si{\micro\meter} and the material is transparent at longer wavelengths. 
The residual sub-bandgap absorption oscillation observed in Figure~\ref{fig:COM_study} (green) for the layer without the metasurface is attributed to Fabry-P\'erot interference in the bonded thin film stack, likely associated with parasitic absorption and\slash or imperfect light collection at the epoxy\slash quartz bonding interface. 
The measured reflectance, transmittance, and absorption spectra, both with and without metasurface, are provided in SI Figure S7. 
The absorption measurements are performed at room temperature with an in-house-built reflection\slash transmission setup integrated with a commercial FTIR system. 
The broadband collimated beam from the FTIR is focused onto the samples with a spot size of $\sim 500$~\si{\micro\meter} at near normal incidence. 
A detailed description of the optical setup and characterization technique is provided in Appendix C.  

The simulated absorption for the measured fabricated geometry is shown by the red dotted curve in Figure~\ref{fig:COM_study}. 
We note that the simulated absorption (red dotted) agrees well with the measured absorption (blue).
The small mismatch at lower wavelengths may be due to the uncertainties in the SEM measurements and the difference in the light source used in the experiment (focused) and simulation (plane wave). 
Compared with the absorption performance of our initial cylindrical pillar design, the fabricated conical nanopillars exhibit a broader, smoother absorption response. 
This broadband behaviour arises because the tapered geometry provides a continuous variation in effective resonator diameter and optical confinement along the pillar height, broadening and spectrally overlapping the Mie-type resonances.  
The simulated structure achieves broadband absorption $82 \pm 5\%$ across the 1.25--1.65~\si{\micro\meter} spectral band, and $\sim 91 \%$ absorption at 1.55~\si{\micro\meter}. 
The normalized electric ($|E/E_0|$, xz--plane) and magnetic ($|H/H_0|$, yz--plane) field distributions at the resonance wavelength 1.55~\si{\micro\meter}, are shown in SI Figure S3. 
The broken vertical symmetry and gradually expanding cross-section of the conical nanopillar alter the internal resonant scattering mechanism. 
The field distributions correspond to the higher-order multipoles, and counter-rotating quadrupolar vortices are visible in the near-field electric and magnetic vector maps. 
These features are consistent with preferential light funneling into the underlying layers and coupling to the quasi-guided modes supported by the underlying InP and InGaAs absorber layers. 
This light-funneling mechanism is clearly visible in the time-averaged normalized Poynting vector map, as illustrated in SI (Figure S2). 

Before concluding, we address a couple of points, first on the effect of absorber thickness reduction on avalanche gain in an avalanche photodiode (APD). 
In a separate absorption and multiplication APD, the avalanche gain is primarily controlled by the multiplication region and therefore will not be affected when the absorber is made thinner. 
In a conventional linear-mode APD, the reduction in gain associated with a thinner vertical structure could potentially be mitigated using a lateral carrier transport and multiplication geometry~\cite{Rituraj2025}. 
Because the avalanche gain in such a lateral architecture depends on the electric-field profile and effective multiplication distance between the n$^+$ and p$^+$ contacts, it is possible to design a device that combines high gain and photodetection efficiency with low dark current. 
Second, in the present work, we chose to focus on optical absorption rather than electrical detector performance. 
However, the results reported here are directly relevant to practical photodetector design. 
Because the InGaAs absorber remains a continuous planar layer, it can in principle be integrated with lateral carrier collection contacts or separate absorption and multiplication architectures, while the non-absorbing InP metasurface provides optical coupling and light trapping. 
This separation of optical field control from carrier collection avoids the need to pattern or individually contact the absorbing region. 
By maintaining high absorption in a reduced absorber volume, this approach may enable detector designs that separately optimize optical absorption and electrical carrier collection.


\section{Conclusion}
\label{sec:Conclusion}

In this work, we demonstrated broadband absorption enhancement in a 1~\si{\micro\meter} thick InGaAs absorber using a monolithically integrated InP dielectric metasurface. 
The fabricated metasurface device achieved approximately $87\%$ absorption at 1.55~\si{\micro\meter} and an average absorption of $90 \pm 5 \%$ across the 1.25--1.65~\si{\micro\meter} telecommunication band, corresponding to nearly a twofold enhancement over the planar InP\slash InGaAs stack. 
Electromagnetic simulations based on the measured conical nanopillar geometry reproduce the broadband response and indicate that the tapered metasurface broadens and overlaps Mie-type resonances, funneling optical energy into the underlying InGaAs absorber.
These results show that a resonant dielectric metasurface can overcome the conventional trade-off between optical absorption and absorber volume in an InGaAs-based photodetector structure. 
By maintaining high optical absorption in a thin InGaAs layer, this architecture preserves the detector design advantages associated with reduced absorber thickness without sacrificing optical coupling.
The monolithic InP\slash InGaAs platform is compatible with established III--V processing and offers a promising route for compact, low-noise infrared photodetectors for telecom, LiDAR, and quantum photonic applications.

\appendix
\renewcommand{\thefigure}{A\arabic{figure}}
\setcounter{figure}{0}

\section{Optical Constants and Thickness Measurement}
\label{app:n_k}

\begin{figure}
    \centering
    \includegraphics[width=0.48\textwidth]{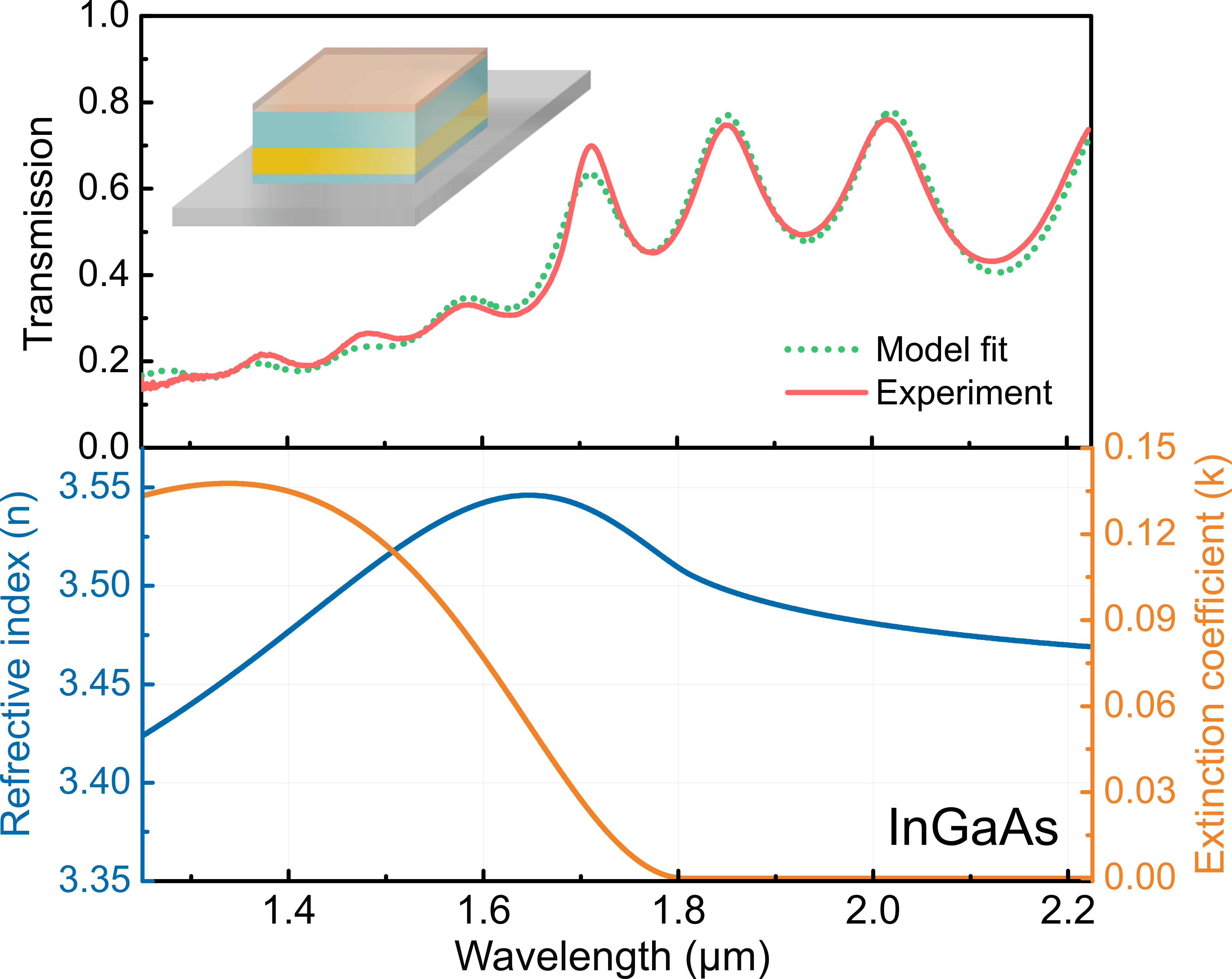}
    \caption{\textbf{Transfer matrix model-based optical constant and thickness measurement.} (Top) Normal incidence transmittance and transfer matrix fit. (Inset) Schematic of the material layered stack used for FTIR measurement. Inset: structure flipped onto quartz with the substrate removed: SiO$_x$ (peach), InP (blue-green), InGaAs (yellow), and quartz (gray).  (Bottom) Extracted optical constants of the InGaAs layer, showing the refractive index ($n$, left axis) and extinction coefficient ($k$, right axis).}
    \label{fig:nk_data}
\end{figure}

To confirm the layer thickness and extract the the mid-infrared optical constants of InGaAs, FTIR transmission measurements were carried out at normal incidence on the multi-layer stack, which included a sputtered silicon oxide (SiO$_x$) hard mask on the InP layer (Figure~\ref{fig:nk_data}, Top, inset). 
We fitted the measured transmittance using the transfer matrix formalism that employs a generalized oscillator model in WVASE ellipsometry software (Figure~\ref{fig:nk_data}, top). 
With the InGaAs (1~\si{\micro\meter}), InP cap (100~nm), and quartz substrate (3~mm) thicknesses fixed, the fit yielded a 155.6~nm SiO$_x$ mask and a $\sim 2$~\si{\micro\meter} InP metasurface layer (Table~\ref{tab:thickness}). Figure~\ref{fig:nk_data} (Bottom) shows the extracted InGaAs refractive index ($n$, left axis) and extinction coefficient ($k$, right axis).
InP optical constants were taken from WVASE library, data from University of Nebraska-Lincoln~\cite{Herzinger1995}. 
The top oxide layer and thick quartz substrate were modeled with a constant refractive index of 1.458. 
The dielectric function of the grown InGaAs was modeled using the Tauc-Lorentz oscillator given by:

\begin{align}
    \varepsilon_{\text{InGaAs}} &= \varepsilon_{\infty} + \varepsilon_{\text{T-L}} \\
    \varepsilon_{\text{T-L}} &= \varepsilon_1 + i\varepsilon_2
\end{align}

The imaginary part of the dielectric function, $\varepsilon_2$, is given by:
\begin{equation}
    \varepsilon_2(E) = 
    \begin{cases} 
      \left[ \frac{A E_o C (E-E_g)^2}{(E^2-E_o^2)^2 + C^2 E^2}\cdot  \frac{1}{E} \right] & \text{for } E > E_g \\
      0 & \text{for } E \leq E_g 
    \end{cases}
\end{equation}

And the real part, $\varepsilon_1$, is derived using the Kramers-Kronig relation:
\begin{equation}
    \varepsilon_1(E) = \frac{2}{\pi} \mathcal{P} \int_{E_g}^{\infty} \frac{\xi \varepsilon_2(\xi)}{\xi^2 - E^2} \, d\xi
\end{equation}

Here, $\varepsilon_{\infty}$ is the high-frequency dielectric constant, $A$ is the amplitude, $C$ is the broadening, $E_0$ is the resonance frequency of the Lorentz oscillator, and $E_g$ is the band gap. 
$\mathcal{P}$ denotes the Cauchy principal value. The fit parameters are shown in Table~\ref{tab:fit_parameters}.

\begin{table}
\caption{Layer thickness measured by ellipsometry.}
\label{tab:thickness}
\begin{ruledtabular}
\begin{tabular}{lcc}
\textbf{Material} & \textbf{Thickness} & \textbf{Fit Error} \\
\hline
SiO$_x$ hard mask  & 155.6 (nm) & 1.8 \\
InP metasurface layer  & 2.0079 (\si{\micro\meter}) & 0.0012 \\
InGaAs  & 1 (\si{\micro\meter}) & Fixed \\
InP capping layer  & 100 (nm) & Fixed \\
Quartz  & 3 (mm) & Fixed \\
\end{tabular}
\end{ruledtabular}
\end{table}

\begin{table}
\caption{Fit parameters for the InGaAs dielectric function.}
\label{tab:fit_parameters}
\begin{ruledtabular}
\begin{tabular}{lcc}
\textbf{Parameter} & \textbf{Fit Value} & \textbf{Fit Error} \\
\hline
$\varepsilon_{\infty}$ & 11.418 & 0.0269 \\
$A$ & 17.56 & 0.128 \\
$E_g=E_n$ (eV) & 0.68651 & 0.00074 \\
$C$ (eV) & 0.269 & 0.00426 \\
\end{tabular}
\end{ruledtabular}
\end{table}

\section{Material Growth, Transfer to Low-Index Substrate, and Substrate Removal}
\label{app:fabrication}

\begin{figure*}
    \centering
    \includegraphics[width=0.75\textwidth]{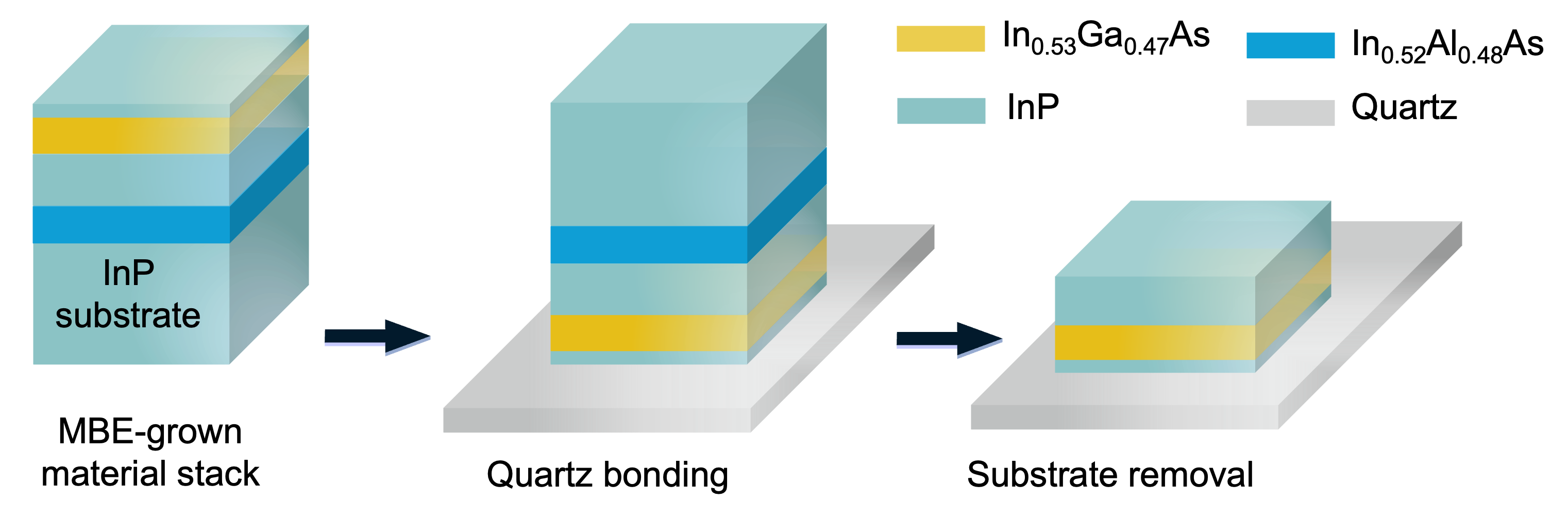}
    \caption{\textbf{Process flow illustrating the MBE-grown material stack, quartz bonding, and removal of the InP substrate and InAlAs etch-stop layer.} The materials are color-coded in the schematic: quartz (gray), InP (blue-green), InAlAs (blue), and InGaAs (yellow).}
    \label{fig:MBE_growth}
\end{figure*}

The lattice-matched InGaAs\slash InAlAs\slash InP heterostructure (Figure~\ref{fig:MBE_growth}) was grown by molecular beam epitaxy (MBE) at IntelliEPI on a 350~\si{\micro\meter} thick $2^{\prime\prime}$ InP substrate. 
From the substrate upward, the stack consists of 1~\si{\micro\meter} In$_{0.52}$Al$_{0.48}$As etch-stop layer, a 2~\si{\micro\meter} InP layer (patterned into the metasurface after flip-chip transfer and substrate removal), a 1~\si{\micro\meter} In$_{0.53}$Ga$_{0.47}$As absorber layer, and a thin $\sim 100$~nm InP cap to passivate and protect the absorber against oxidation during material processing.
The grown wafer was diced into smaller chips and flip-chip bonded (epi-side down) onto a cleaned low-index quartz carrier using a thin, uniform layer of BGF7160 contact adhesive to minimize interfacial voids (Figure~\ref{fig:MBE_growth}). 
The assembly was cured under controlled temperature and pressure to provide mechanical support for substrate removal. 
To preserve surface flatness and prevent stack damage, the bulk InP substrate was removed in stages: 220--230~\si{\micro\meter} by mechanical polishing, $\sim$100~\si{\micro\meter} via wet etching in HCl:H$_3$PO$_4$ (1:1), and the remaining $\sim$20--30~\si{\micro\meter} using a more selective HCl:H$_3$PO$_4$:CH$_3$COOH (1:1:2) solution for improved uniformity. 
Finally, the InAlAs etch-stop layer was selectively stripped (Figure~\ref{fig:MBE_growth}) using H$_2$O$_2$:H$_3$PO$_4$:H$_2$O (1:1:38) at $\sim$100~nm/min with negligible etching of the underlying InP.

\section{Optical Characterization and SEM Measurements}
\label{sec:Measurement}

Reflection and transmission measurements were performed using a home-built optical module coupled to a Nicolet iS50R FTIR spectrometer. 
The system is equipped with a KBr beamsplitter which provides an effective broadband infrared operating range of 1.25~\si{\micro\meter} to 25~\si{\micro\meter}. 
The $\sim$1~cm beam exiting the spectrometer was first focused through a 500~\si{\micro\meter} spatial-filtering aperture using a 4-inch focal length off-axis parabolic (OAP) gold mirror. 
A second identical OAP mirror then re-collimated the beam, after which flat gold mirrors steered it to a third matched OAP mirror that focused the light onto the sample.
This 1:1 imaging relay maintained a $\sim$500~\si{\micro\meter} spot size at near-normal incidence to minimize divergence and wide-angle scattering losses. 
A flip-mounted GaAs beamsplitter switched between reflection and transmission paths, directing the signal to an InSb detector. Reflectance ($R$) and transmittance ($T$) were normalized to a gold mirror and an open optical path, respectively. 
The optical absorption of the devices was calculated by $A = 1 - R - T$.

To precisely determine the geometric parameters of the fabricated metasurface, cross-sectional scanning electron microscopy (SEM) was performed. 
The sample was mounted on a $\ang{70}$ tilted holder and rotated to align the incident electron beam with the cleaved cross-section of the fabricated nanopillar array. 
A conductive copper tape was applied across the sample edge to establish a grounding path and suppress charging-induced image drift caused by the thick, insulating quartz substrate. 
Finally, imaging was conducted at a reduced beam current and an accelerating voltage of \qty{15}{\kilo\volt} to prevent electron-beam-induced damage to the nanostructures.

\vspace{1em}
\begin{acknowledgments}
This work was supported in part by the U.S. Department of Energy, Office of Science, under Contract No. DE-SC0022773 to Sivananthan Laboratories, Inc.; by Sivananthan Laboratories, Inc. through Subcontract No. 2773-22-SUOI-0001 to the University of Iowa; and by the Air Force Office of Scientific Research under Award No. FA9550-25-1-0273. R. Bangari acknowledges support from the U.S. National Science Foundation under Grant No. 2236807. A portion of this work was carried out at the University of Iowa Materials Analysis, Testing, and Fabrication Facility. The authors thank Matthew Bellus for assistance with early optical measurements and experimental setup, and Ravitej Uppu for providing access to COMSOL Multiphysics computational resources.
\end{acknowledgments}

\bibliographystyle{unsrt}
\bibliographystyle{abbrv}
\bibliography{Metasurface}

@article{Acconcia2023,
  title={Timing measurements with silicon single photon avalanche diodes: principles and perspectives},
  author={Acconcia, Giulia and Ceccarelli, Francesco and Gulinatti, Angelo and Rech, Ivan},
  journal={Optics Express},
  volume={31},
  number={21},
  pages={33963--33999},
  year={2023},
  publisher={Optica Publishing Group}
}

@article{Avesani2021,
   title = {Full daylight quantum-key-distribution at 1550 nm enabled by integrated silicon photonics},
   author = {M. Avesani and L. Calderaro and M. Schiavon and A. Stanco and C. Agnesi and A. Santamato and M. Zahidy and A. Scriminich and G. Foletto and G. Contestabile and M. Chiesa and D. Rotta and M. Artiglia and A. Montanaro and M. Romagnoli and V. Sorianello and F. Vedovato and G. Vallone and P. Villoresi},
   doi = {10.1038/s41534-021-00421-2},
   issn = {20566387},
   issue = {1},
   journal = {npj Quantum Information 2021 7:1},
   month = {6},
   pages = {93-},
   publisher = {Nature Publishing Group},
   volume = {7},
   url = {https://www.nature.com/articles/s41534-021-00421-2},
   year = {2021}
}

@article{Babicheva2024,
  title={Mie-resonant metaphotonics},
  author={Babicheva, Viktoriia E and Evlyukhin, Andrey B},
  journal={Advances in Optics and Photonics},
  volume={16},
  number={3},
  pages={539--658},
  year={2024},
  publisher={Optica Publishing Group}
}

@article{Bonod2021,
   title = {All-dielectric Mie-resonant metaphotonics},
   author = {Nicolas Bonod and Yuri Kivshar},
   doi = {10.5802/CRPHYS.31},
   issn = {18781535},
   issue = {45},
   journal = {Comptes Rendus Physique},
   pages = {425-442},
   publisher = {Academie des sciences},
   volume = {21},
   year = {2021}
}

@article{Buller2010,
   title = {Single-photon generation and detection},
   author = {G. S. Buller and R. J. Collins},
   doi = {10.1088/0957-0233/21/1/012002},
   issn = {13616501},
   issue = {1},
   journal = {Meas. Sci. Technol.},
   pages = {012002},
   publisher = {Institute of Physics Publishing},
   volume = {21},
   year = {2010}
}

@article{Campbell2007,
   title = {Recent advances in telecommunications avalanche photodiodes},
   author = {Joe C. Campbell},
   doi = {10.1109/JLT.2006.888481},
   issn = {07338724},
   issue = {1},
   journal = {Journal of Lightwave Technology},
   pages = {109-121},
   publisher = {Institute of Electrical and Electronics Engineers Inc.},
   volume = {25},
   url = {https://ieeexplore.ieee.org/document/4137571},
   year = {2007}
}

@inproceedings{Chen2023,
  title={Surface plasmon enhanced InGaAs/InP APD based on mass-produced epitaxial materials},
  author={Chen, Qingmin and Xie, Xiumin and Xie, Heping and Qin, Wenzhi and Jiang, Ruomei and Liang, Pigang and Shu, Yuxin and Xie, Qian and Dai, Qian and Song, Hai-Zhi},
  booktitle={International Conference on Optoelectronic Information and Functional Materials (OIFM 2023)},
  volume={12781},
  pages={902--907},
  year={2023},
  organization={SPIE}
}

@article{Chowdhury2024,
   title = {Resonant structure for improved directionality and extraction of single photons},
   author = {Sagar Chowdhury and Rituraj and Srini Krishnamurthy and Vidya Praveen Bhallamudi},
   doi = {10.1088/2515-7647/AD9718},
   isbn = {128.255.71.22},
   issn = {2515-7647},
   issue = {1},
   journal = {Journal of Physics: Photonics},
   month = {12},
   pages = {015009},
   publisher = {IOP Publishing},
   volume = {7},
   url = {https://iopscience.iop.org/article/10.1088/2515-7647/ad9718 https://iopscience.iop.org/article/10.1088/2515-7647/ad9718/meta},
   year = {2024}
}

@article{Chowdhury2025,
   title = {Novel design paradigm for highly efficient and low noise photodetectors},
   author = {Sagar Chowdhury and Rituraj and Srini Krishnamurthy and Vidya Praveen Bhallamudi},
   doi = {10.1088/2515-7647/adc90b},
   isbn = {128.255.71.22},
   issn = {25157647},
   issue = {2},
   journal = {Journal of Physics: Photonics},
   month = {4},
   pages = {025029},
   publisher = {IOP Publishing},
   volume = {7},
   url = {https://iopscience.iop.org/article/10.1088/2515-7647/adc90b https://iopscience.iop.org/article/10.1088/2515-7647/adc90b/meta},
   year = {2025}
}

@article{Chen2022,
  author = {Cheng Chen and Yanhua Liu and Zhou-Ying Jiang and Chong Shen and Ye Zhang and Fan Zhong and Linsen Chen and Shining Zhu and Hui Liu},
  title = {Large-area long-wave infrared broadband all-dielectric metasurface absorber based on maskless laser direct writing lithography},
  journal = {Optics Express},
  volume = {30},
  number = {8},
  pages = {13391-13403},
  year = {2022},
  doi = {10.1364/OE.447783}
}

@article{Eisaman2011,
  title={Invited review article: Single-photon sources and detectors},
  author={Eisaman, Matthew D and Fan, Jingyun and Migdall, Alan and Polyakov, Sergey V},
  journal={Review of scientific instruments},
  volume={82},
  number={7},
  year={2011},
  publisher={AIP Publishing}
}

@article{Fan2002,
   title = {Analysis of guided resonances in photonic crystal slabs},
   author = {Shanhui Fan and J. D. Joannopoulos},
   doi = {10.1103/PhysRevB.65.235112},
   issn = {1550235X},
   issue = {23},
   journal = {Physical Review B - Condensed Matter and Materials Physics},
   pages = {1-8},
   volume = {65},
   year = {2002}
}

@article{Gao2017,
  title={Photon-trapping microstructures enable high-speed high-efficiency silicon photodiodes},
  author={Gao, Yang and Cansizoglu, Hilal and Polat, Kazim G and Ghandiparsi, Soroush and Kaya, Ahmet and Mamtaz, Hasina H and Mayet, Ahmed S and Wang, Yinan and Zhang, Xinzhi and Yamada, Toshishige and Ekaterina Ponizovskaya Devine and Aly F Elrefaie and Shih-Yuan Wang and M Saif Islam},
  journal={Nature Photonics},
  volume={11},
  number={5},
  pages={301--308},
  year={2017},
  publisher={Nature Publishing Group UK London}
}

@article{Geum2024,
  author = {Dae-Myeong Geum and Jinha Lim and Junho Jang and Seungyeop Ahn and SeongKwang Kim and Joonsup Shim and Bong Ho Kim and Juhyuk Park and Woo Jin Baek and Jaeyong Jeong and SangHyeon Kim},
  title = {Highly-efficient (>70\%) and Wide-spectral (400--1700 nm) sub-micron-thick InGaAs photodiodes for future high-resolution image sensors},
  journal = {Light: Science \& Applications},
  volume = {13},
  pages = {311},
  year = {2024},
  doi = {10.1038/s41377-024-01652-6}
}

@article{Gisin2007,
   title = {Quantum communication},
   author = {Nicolas Gisin and Rob Thew},
   doi = {10.1038/nphoton.2007.22},
   issn = {17494885},
   issue = {3},
   journal = {Nature Photon.},
   month = {3},
   pages = {165-171},
   volume = {1},
   year = {2007}
}

@article{Goltsman2001,
   title = {Picosecond superconducting single-photon optical detector},
   author = {G. N. Gol'tsman and O. Okunev and G. Chulkova and A. Lipatov and A. Semenov and K. Smirnov and B. Voronov and A. Dzardanov and C. Williams and Roman Sobolewski},
   doi = {10.1063/1.1388868},
   issn = {00036951},
   issue = {6},
   journal = {Appl. Phys. Lett.},
   month = {8},
   pages = {705-707},
   volume = {79},
   year = {2001}
}

@article{Grayli2025,
  title={Near-unity absorption in semiconductor metasurfaces using Kerker interference},
  author={Grayli, Sasan V and Patel, Tarun and van Kasteren, Brad and Kokilathasan, Sathursan and Tekcan, Burak and Tam, Man Chun Alan and Losin, William Fredrick and Odinotski, Sarah and Tsen, Adam W and Wasilewski, Zbigniew R and others},
  journal={Nano Letters},
  volume={25},
  number={23},
  pages={9362},
  year={2025}
}

@article{Gupta2025,
  title={Guided-mode resonance dispersion engineering on a SiN-based integrated photonic platform for diverse polarization state generation},
  author={Gupta, Nitish Kumar and P, Venkatachalam and Gali, Sushma and Selvaraja, Shankar Kumar},
  journal={Optics Letters},
  volume={50},
  number={14},
  pages={4578--4581},
  year={2025},
  publisher={Optica Publishing Group}
}

@article{He2022,
   title = {High photon detection efficiency InGaAs/InP single photon avalanche diode at 250 K},
   author = {Tingting He and Xiaohong Yang and Yongsheng Tang and Rui Wang and Yijun Liu},
   doi = {10.1088/1674-4926/43/10/102301},
   issn = {16744926},
   issue = {10},
   journal = {Journal of Semiconductors},
   month = {10},
   publisher = {Institute of Physics},
   volume = {43},
   year = {2022}
}

@article{Herzinger1995,
   title = {InP optical constants between 0.75 and 5.0 eV determined by variable-angle spectroscopic ellipsometry},
   author = {C. M. Herzinger and Paul G. Snyder and B. Johs and John A. Woollam and C. M. Herzinger and Paul G. Snyder and B. Johs and John A. Woollam},
   journal = {Department of Electrical and Computer Engineering: Faculty Publications},
   month = {2},
   url = {https://digitalcommons.unl.edu/electricalengineeringfacpub/59},
   year = {1995}
}

@article{Hiraoka2026,
  author = {Ikue Hiraoka and Masashi Miyata and Yuki Yamada and Toshikazu Hashimoto and Fumito Nakajima},
  title = {All-InP metasurface operating at telecom wavelengths},
  journal = {Japanese Journal of Applied Physics},
  volume = {65},
  pages = {050905},
  year = {2026},
  doi = {10.35848/1347-4065/ae4700}
}

@article{Itzler2011,
  title={Advances in InGaAsP-based avalanche diode single photon detectors},
  author={Itzler, Mark A and Jiang, Xudong and Entwistle, Mark and Slomkowski, Krystyna and Tosi, Alberto and Acerbi, Fabio and Zappa, Franco and Cova, Sergio},
  journal={Journal of Modern Optics},
  volume={58},
  number={3-4},
  pages={174--200},
  year={2011},
  publisher={Taylor \& Francis}
}

@article{Jiang2007,
   title = {InGaAsP-InP avalanche photodiodes for single photon detection},
   author = {Xudong Jiang and Mark A. Itzler and Rafael Ben-Michael and Krystyna Slomkowski},
   doi = {10.1109/JSTQE.2007.903001},
   issn = {1077260X},
   issue = {4},
   journal = {IEEE Journal on Selected Topics in Quantum Electronics},
   month = {7},
   pages = {895-904},
   volume = {13},
   url = {https://ieeexplore.ieee.org/abstract/document/4303043},
   year = {2007}
}

@article{Kapron1970,
   title = {Radiation losses in glass optical waveguides},
   author = {F. P. Kapron and D. B. Keck and R. D. Maurer},
   doi = {10.1063/1.1653255},
   issn = {0003-6951},
   issue = {10},
   journal = {Applied Physics Letters},
   month = {11},
   pages = {423-425},
   publisher = {AIP Publishing},
   volume = {17},
   url = {/aip/apl/article/17/10/423/42220/RADIATION-LOSSES-IN-GLASS-OPTICAL-WAVEGUIDES},
   year = {1970}
}

@article{Kivshar2017,
   title = {Meta-Optics with Mie Resonances},
   author = {Yuri Kivshar and Andrey Miroshnichenko},
   doi = {10.1364/OPN.28.1.000024},
   issn = {1541-3721},
   issue = {1},
   journal = {Optics and Photonics News, Vol. 28, Issue 1, pp. 24-31},
   month = {1},
   pages = {24-31},
   publisher = {Optica Publishing Group},
   volume = {28},
   url = {https://opg.optica.org/abstract.cfm?uri=opn-28-1-24 https://opg.optica.org/opn/abstract.cfm?uri=opn-28-1-24},
   year = {2017}
}

@article{Kruk2017,
   title = {Functional Meta-Optics and Nanophotonics Govern by Mie Resonances},
   author = {Sergey Kruk and Yuri Kivshar},
   doi = {10.1021/ACSPHOTONICS.7B01038},
   issn = {23304022},
   issue = {11},
   journal = {ACS Photonics},
   month = {11},
   pages = {2638-2649},
   publisher = {American Chemical Society},
   volume = {4},
   year = {2017}
}

@article{Kumar2025,
   title = {Plasmonic metasurface-integrated graphene/InGaAs heterostructures for high-efficiency broadband photodetection},
   author = {Anuj Kumar and Ghanendra Kumar and Chakresh Kumar},
   doi = {10.1007/S00339-025-09197-0},
   issn = {1432-0630},
   issue = {1},
   journal = {Applied Physics A 2025 132:1},
   month = {12},
   pages = {8-},
   publisher = {Springer},
   volume = {132},
   url = {https://link.springer.com/article/10.1007/s00339-025-09197-0},
   year = {2025}
}

@article{Liang2024,
   title = {Evolution of laser technology for automotive LiDAR, an industrial viewpoint},
   author = {Dong Liang and Cheng Zhang and Pengfei Zhang and Song Liu and Huijie Li and Shouzhu Niu and Ryan Z. Rao and Li Zhao and Xiaochi Chen and Hanxuan Li and Yijie Huo},
   doi = {10.1038/s41467-024-51975-6},
   issn = {2041-1723},
   issue = {1},
   journal = {Nature Communications 2024 15:1},
   month = {9},
   pages = {7660-},
   pmid = {39227565},
   publisher = {Nature Publishing Group},
   volume = {15},
   url = {https://www.nature.com/articles/s41467-024-51975-6},
   year = {2024}
}

@article{Liu2014,
  title={Approaching total absorption at near infrared in a large area monolayer graphene by critical coupling},
  author={Liu, Yonghao and Chadha, Arvinder and Zhao, Deyin and Piper, Jessica R and Jia, Yichen and Shuai, Yichen and Menon, Laxmy and Yang, Hongjun and Ma, Zhenqiang and Fan, Shanhui and others},
  journal={Applied Physics Letters},
  volume={105},
  number={18},
  year={2014},
  publisher={AIP Publishing}
}

@article{Liu2025,
   title = {High-speed avalanche photodiodes for optical communication},
   author = {Tianhong Liu and Tianhong Liu and Guohao Yang and Guohao Yang and Jinping Li and Cunzhu Tong},
   doi = {10.1364/PRJ.544561},
   issn = {2327-9125},
   issue = {6},
   journal = {Photonics Research, Vol. 13, Issue 6, pp. 1438-1451},
   month = {6},
   pages = {1438-1451},
   publisher = {Optica Publishing Group},
   volume = {13},
   url = {https://opg.optica.org/viewmedia.cfm?uri=prj-13-6-1438&seq=0&html=true https://opg.optica.org/abstract.cfm?uri=prj-13-6-1438 https://opg.optica.org/prj/abstract.cfm?uri=prj-13-6-1438},
   year = {2025}
}

@article{Lotfiani2024,
  author = {Ahmad Lotfiani and Hamed Dehdashti Jahromi},
  title = {Guided-Mode Resonance Enhanced Ge-on-Si Self-Powered Surface Illuminated Photodetector for Ultrahigh-Speed Optical Communication Systems},
  journal = {IEEE Sensors Journal},
  volume = {24},
  number = {24},
  pages = {40669-40677},
  year = {2024},
  doi = {10.1109/JSEN.2024.3485510}
}

@article{Lu2021,
   title = {Quantum-dot single-photon sources for the quantum internet},
   author = {Chao Yang Lu and Jian Wei Pan},
   doi = {10.1038/s41565-021-01033-9},
   issn = {17483395},
   issue = {12},
   journal = {Nat. Nanotechnol.},
   month = {12},
   pages = {1294},
   pmid = {34887534},
   publisher = {Nature Research},
   volume = {16},
   year = {2021}
}

@article{Marsili2013,
  title={Detecting single infrared photons with 93\% system efficiency},
  author={Marsili, Francesco and Verma, Varun B and Stern, Jeffrey A and Harrington, Susanmarie and Lita, Adriana E and Gerrits, Thomas and Vayshenker, Igor and Baek, Burm and Shaw, Matthew D and Mirin, Richard P and others},
  journal={Nature Photonics},
  volume={7},
  number={3},
  pages={210--214},
  year={2013},
  publisher={Nature Publishing Group UK London}
}

@article{Marsili2011,
   title = {Single-photon detectors based on ultra-narrow superconducting nanowires},
   author = {Francesco Marsili and Faraz Najafi and Eric Dauler and Francesco Bellei and Xiaolong Hu and Maria Csete and Richard J. Molnar and Karl K. Berggren},
   doi = {10.1021/nl2005143},
   issn = {15306984},
   issue = {5},
   journal = {Nano Lett.},
   month = {5},
   pages = {2048-2053},
   volume = {11},
   year = {2011}
}

@article{Miya1979,
   title = {Ultimate low-loss single-mode fibre at 1.55 $\mu$m},
   author = {T. Miya and Y. Terunuma and T. Hosaka and T. Miyashita},
   doi = {10.1049/EL:19790077},
   issn = {00135194},
   issue = {4},
   journal = {Electronics Letters},
   month = {2},
   pages = {106-108},
   publisher = {IEE},
   volume = {15},
   url = {/doi/pdf/10.1049/el%3A19790077?download=true},
   year = {1979}
}

@article{Morrison2023,
   title = {Single-emitter quantum key distribution over 175 km of fibre with optimised finite key rates},
   author = {Christopher L. Morrison and Roberto G. Pousa and Francesco Graffitti and Zhe Xian Koong and Peter Barrow and Nick G. Stoltz and Dirk Bouwmeester and John Jeffers and Daniel K.L. Oi and Brian D. Gerardot and Alessandro Fedrizzi},
   doi = {10.1038/s41467-023-39219-5},
   issn = {2041-1723},
   issue = {1},
   journal = {Nature Communications 2023 14:1},
   month = {6},
   pages = {3573-},
   pmid = {37328483},
   publisher = {Nature Publishing Group},
   volume = {14},
   url = {https://www.nature.com/articles/s41467-023-39219-5},
   year = {2023}
}

@article{Niclass2015,
   title = {Development of automotive LIDAR},
   author = {Cristiano Niclass and Daisuke Inoue and Hiroyuki Matsubara and Tadashi Ichikawa and Mineki Soga},
   doi = {10.1002/ecj.11672},
   issn = {19429541},
   issue = {5},
   journal = {Electron. Commun. Jpn.},
   month = {5},
   pages = {1476-1480},
   publisher = {Wiley-Liss Inc.},
   volume = {98},
   year = {2015}
}

@book{Novotny2006,
  title={Principles of nano-optics},
  author={Novotny, Lukas and Hecht, Bert and others},
  volume={2},
  year={2006},
  publisher={Cambridge university press New York, US}
}

@article{Odinotski2026,
  title={Enhancing the performance of single-photon avalanche diodes using semiconductor metasurfaces},
  author={Odinotski, S and Kokilathasan, S and deGooyer, J and van Kasteren, B and Bourgoin, J-P and Grayli, SV and Reimer, ME},
  journal={APL Engineering Physics},
  volume={1},
  number={1},
  year={2026},
  publisher={AIP Publishing}
}

@article{Piper2014,
   title = {Total Absorption in a Graphene Monolayer in the Optical Regime by Critical Coupling with a Photonic Crystal Guided Resonance},
   author = {Jessica R. Piper and Shanhui Fan},
   doi = {10.1021/ph400090p},
   issn = {23304022},
   issue = {4},
   journal = {ACS Photonics},
   month = {4},
   pages = {347-353},
   publisher = {American Chemical Society},
   volume = {1},
   url = {/doi/pdf/10.1021/ph400090p?ref=article_openPDF},
   year = {2014}
}

@article{Rituraj2025,
  title={Highly sensitive and efficient 1550 nm photodetector for room temperature operation},
  author={Rituraj and Yu, Zhi Gang and Kandegedara, RMEB and Fan, Shanhui and Krishnamurthy, Srini},
  journal={AIP Advances},
  volume={15},
  number={1},
  year={2025},
  publisher={AIP Publishing}
}

@article{Royo2019,
   title = {An Overview of Lidar Imaging Systems for Autonomous Vehicles},
   author = {Santiago Royo and Maria Ballesta-Garcia},
   doi = {10.3390/APP9194093},
   issn = {2076-3417},
   issue = {19},
   journal = {Applied Sciences 2019, Vol. 9, Page 4093},
   month = {9},
   pages = {4093},
   publisher = {Multidisciplinary Digital Publishing Institute},
   volume = {9},
   url = {https://www.mdpi.com/2076-3417/9/19/4093/htm https://www.mdpi.com/2076-3417/9/19/4093},
   year = {2019}
}

@article{Saalbach2026,
   title = {Recent advances in single-photon detection towards the short-wave infrared spectral region},
   author = {Lisa Saalbach and Fiona Fleming and Xin Yi and Gerald S. Buller},
   doi = {10.1080/23746149.2025.2611978},
   issn = {23746149},
   issue = {1},
   journal = {Advances in Physics: X},
   month = {12},
   pages = {2611978},
   publisher = {Taylor \& Francis},
   volume = {11},
   url = {https://www.tandfonline.com/doi/pdf/10.1080/23746149.2025.2611978},
   year = {2026}
}

@article{Spinelli2012,
  title={Broadband omnidirectional antireflection coating based on subwavelength surface Mie resonators},
  author={Spinelli, P and Verschuuren, MA and Polman, A},
  journal={Nature communications},
  volume={3},
  number={1},
  pages={692},
  year={2012},
  publisher={Nature Publishing Group UK London}
}

@article{Song2021,
  author = {Jinwen Song and Shuai Yuan and Chengcong Cui and Yuxi Wang and Zhiyong Li and Alan X. Wang and Cheng Zeng and Jinsong Xia},
  title = {High-efficiency and high-speed germanium photodetector enabled by multiresonant photonic crystal},
  journal = {Nanophotonics},
  volume = {10},
  number = {3},
  pages = {1081--1087},
  year = {2021},
  doi = {10.1515/nanoph-2020-0455}
}

@article{Ulku2026,
   title = {Reduction in Dark Current in Photodiodes: A Review},
   author = {Alper Ülkü and Ralph Potztal and Tobias Blaettler and Cengiz Tuğsav Küpçü and Reto Besserer and Dietmar Bertsch and Tina Strüning and Samuel Huber},
   doi = {10.3390/MI17040458},
   issn = {2072-666X},
   issue = {4},
   journal = {Micromachines 2026, Vol. 17, Page 458},
   month = {4},
   pages = {458},
   publisher = {Multidisciplinary Digital Publishing Institute},
   volume = {17},
   url = {https://www.mdpi.com/2072-666X/17/4/458/htm https://www.mdpi.com/2072-666X/17/4/458},
   year = {2026}
}

@article{Wang1990,
  title={Guided-mode resonances in planar dielectric-layer diffraction gratings},
  author={Wang, SS and Magnusson, Robert and Bagby, Jonathan S and Moharam, MG},
  journal={Journal of the Optical Society of America A},
  volume={7},
  number={8},
  pages={1470--1474},
  year={1990},
  publisher={Optical Society of America}
}

@article{Wang2025,
  title={Advances and perspectives in single photon detectors: principles, materials, cooling systems, and applications},
  author={Wang, Lei and Ye, Yingjie and Kong, Deyao and Bai, Tongzheng and Yao, Xinqi and Yuan, Shuaishuai and Zou, Peng and Zhai, Wenchao and Xia, Maopeng},
  journal={Advanced Optical Materials},
  volume={13},
  number={19},
  pages={2500138},
  year={2025},
  publisher={Wiley Online Library}
}

@article{Wu2017,
   title = {Improving the timing jitter of a superconducting nanowire single-photon detection system},
   author = {Junjie Wu and Lixing You and Sijing Chen and Hao Li and Yuhao He and Chaolin Lv and Zhen Wang and Xiaoming Xie},
   doi = {10.1364/ao.56.002195},
   issn = {0003-6935},
   issue = {8},
   journal = {Applied Optics},
   month = {3},
   pages = {2195},
   pmid = {28375312},
   publisher = {The Optical Society},
   volume = {56},
   year = {2017}
}

@article{Zang2017,
   title = {Silicon single-photon avalanche diodes with nano-structured light trapping},
   author = {Kai Zang and Xiao Jiang and Yijie Huo and Xun Ding and Matthew Morea and Xiaochi Chen and Ching Ying Lu and Jian Ma and Ming Zhou and Zhenyang Xia and Zongfu Yu and Theodore I. Kamins and Qiang Zhang and James S. Harris},
   doi = {10.1038/s41467-017-00733-y},
   issn = {20411723},
   issue = {1},
   journal = {Nature Communications 2017 8:1},
   month = {9},
   pages = {628-},
   pmid = {28931815},
   publisher = {Nature Publishing Group},
   volume = {8},
   url = {https://www.nature.com/articles/s41467-017-00733-y},
   year = {2017}
}

@article{Zhang2022,
   title = {Metalens array for InGaAs/InP avalanche photodiodes at optical-communication wavelengths},
   author = {Hewei Zhang and Yanli Zhao and Qian Li and Yang Tian and Wenqiang Ding and Zebiao Lin and Xuyang Feng and Xuzhen Yu},
   doi = {10.1016/j.optcom.2022.128159},
   issn = {00304018},
   journal = {Optics Communications},
   month = {7},
   publisher = {Elsevier B.V.},
   volume = {514},
   year = {2022}
}

@article{Zhang2015,
   title = {Advances in InGaAs/InP single-photon detector systems for quantum communication},
   author = {Jun Zhang and Mark A. Itzler and Hugo Zbinden and Jian Wei Pan},
   doi = {10.1038/lsa.2015.59},
   issn = {20477538},
   journal = {Light: Science and Applications},
   month = {5},
   publisher = {Nature Publishing Group},
   volume = {4},
   year = {2015}
}

@article{Zhou2022,
   title = {Germanium Metasurfaces with Lattice Kerker Effect in Near-Infrared Photodetectors},
   author = {Zhong-Xing Zhou and Ming-Jyun Ye and Min-Wen Yu and Jhen-Hong Yang and Kuan-Lin Su and Chung-Ching Yang and Cheng-Yeh Lin and Viktoriia E. Babicheva and Ivan V. Timofeev and Kuo-Ping Chen},
   doi = {10.1021/acsnano.1c11326},
   journal = {ACS Nano},
   month = {5},
   volume = {16},
      pages = {5994-6001},
   year = {2022}
}

@article{Zhu2026,
  author = {Yicheng Zhu and Wenjuan Wang and Min Zhou and Huidan Qu and Zhi Zhen and Pingping Chen and Wei Lu},
  title = {Monolithic Integration of InP Metalens With InGaAs/InP Single Photon Avalanche Diode},
  journal = {IEEE Photonics Technology Letters},
  volume = {38},
  number = {4},
  pages = {271--274},
  year = {2026},
  doi = {10.1109/LPT.2025.3627444}
}

\end{document}